\documentclass[
    10pt,
    aps,
    prl,
    twocolumn,
    superscriptaddress,
    nobibnotes,
    floatfix
]{revtex4-2}

\pdfoutput=1

\usepackage[utf8]{inputenc}
\usepackage[T1]{fontenc}
\usepackage[english]{babel}
\usepackage{microtype}

\usepackage{graphicx}

\usepackage[
    colorlinks,
    linkcolor=black,
    urlcolor=black,
    citecolor=black
]{hyperref}

\usepackage{amsthm}
\usepackage{amssymb}
\usepackage{amsmath}
\usepackage{braket}
\newcommand{\ketbra}[2]{{|{#1}\rangle}{\langle{#2}|}}

\usepackage{thmtools, thm-restate}

\usepackage{algorithm}
\usepackage{algpseudocode}
\floatname{algorithm}{Protocol}
\algrenewcommand\algorithmicrequire{\textbf{Input:}}
\algrenewcommand\algorithmicensure{\textbf{Output:}}

\newcommand{\E}{\mathbb{E}}
\newcommand{\Var}{\mathbb{V}}
\newcommand{\Tr}{\mathrm{Tr}}
\newcommand{\bigO}{\mathcal{O}}

\usepackage{xcolor}

\begin{document}

\title{Optimal characterization of graph-diagonal states for quantum networks}

\author{Matheus Moreno}
\email{matheus.moreno@lip6.fr}
\affiliation{Principles of Informatics Research Division, National Institute of Informatics, 2-1-2 Hitotsubashi, Chiyoda-ku, Tokyo, 101-8430, Japan}
\affiliation{Sorbonne Universit\'{e}, Paris F-75005, France}

\author{David Elkouss}
\affiliation{Networked Quantum Devices Unit, Okinawa Institute of Science and Technology Graduate University, Okinawa, Japan}

\author{Akihito Soeda}
\affiliation{Principles of Informatics Research Division, National Institute of Informatics, 2-1-2 Hitotsubashi, Chiyoda-ku, Tokyo, 101-8430, Japan}
\affiliation{Informatics Program, Graduate Institute for Advanced Studies, SOKENDAI, 2-1-2 Hitotsubashi, Chiyoda-ku, Tokyo 101-8430, Japan}
\affiliation{Department of Physics, Graduate School of Science, The University of Tokyo, 7-3-1 Hongo, Bunkyo-ku, Tokyo 113-0033, Japan}

\date{\today}

\begin{abstract}
Efficiently characterizing resources is essential for achieving large-scale quantum communication. Here, we consider the problem of learning a distributed graph state by revisiting the Bell Sampling for Quantum Networks protocol, which utilizes local Bell measurements and classical post-processing to estimate the graph-diagonal elements of a density matrix, enabling full reconstruction for incoherent mixtures. In particular, we prove that, for fixed confidence and lower-bounded fidelity, this strategy's sample complexity matches that of a fully coherent measurement setup, thus demonstrating that local operations and classical communication can achieve minimax-optimal scaling in practical scenarios. We also review a lightweight version of the method, devised to learn a single diagonal entry---including the state's fidelity---with reduced computational overhead. Numerical simulations corroborate our analytical predictions, showing that Bell sampling is a sample-efficient solution for quantum state characterization in near- and long-term network architectures.
\end{abstract}

\maketitle

\section{Introduction}

As the promise of a fully-fledged quantum internet draws near~\cite{kimble2008,wehner2018,wei2022}, developing efficient characterization protocols~\cite{hashim2025,eisert2020} becomes increasingly paramount. These methods allow us to assess network performance---which is highly susceptible to noise, losses, and adversarial attacks~\cite{pirandola2020}---by learning a distributed state $\rho$ from its copies. However, because generating and distributing entanglement is arguably the most operationally expensive step in near-term architectures, their consumption must be deliberate. Network optimization then becomes a balancing act between information needs and resource usage. In this work, we examine how trusted, spatially separated parties can verify the quality of a target state using as few copies as possible.

Over the past decades, graph states~\cite{hein2006} have become a favored resource class for distributed applications~\cite{danos2007,markham2008,broadbent2009,zwerger2013,pirker2018}. Every graph state is a stabilizer state, meaning we can construct a basis from it where each orthogonal subspace corresponds to a subset of Pauli errors. The diagonal of $\rho$ in this so-called graph-state basis thus contains exponential information regarding its noise profile. Additionally, the graph-diagonal form of $\rho$ is commonplace in multipartite distillation protocols~\cite{kruszynska2006,aschauer2005} and, in this case, its diagonal characterizes the state completely. Estimating these values is not as difficult as state tomography~\cite{aaronson2018,brandao2019,huang2020} or spectrum estimation~\cite{keyl2001,odonnell2015,pelecanos2025}; instead, it reduces to learning a classical discrete probability distribution. Nevertheless, implementing the optimal projective measurement through inverse controlled-phase operations requires sacrificing entanglement to apply these nonlocal gates remotely~\cite{bandyopadhyay2009}. Another approach would be to estimate Pauli product shadows locally~\cite{huang2020}, but naively that could still incur an exponential penalty~\cite{chen2024}. One might then naturally ask: can we constrain ourselves to local operations and classical communication (LOCC) and still achieve sample efficiency under practical scenarios?

The Bell Sampling for Quantum Networks (BSQN) protocol~\cite{wang2025} answers this question in the affirmative. Its authors have shown that, given a graph state distributed across $n$ nodes, each holding one qubit, $\bigO(n/\varepsilon^4)$ samples suffice to ensure the estimated diagonal is $\varepsilon$-close to its target in the 2-norm for fixed confidence $\delta$. Moreover, inspired by direct fidelity estimation~\cite{flammia2011}, they proposed a lightweight version of the algorithm to compute a subset of entries efficiently in space and time. Both methods assume i.i.d.\ copies, local access to a 2-qubit quantum memory, trusted Bell measurements, and that the fidelity $F$ of $\rho$ with respect to a known graph state is greater than $1/2$---a sensible promise for functional regimes~\cite{stephenson2020,pompili2021,krutyanskiy2023}.

This paper seeks to shed new light on the BSQN protocol. Our main contribution is to prove that, assuming $F > 1/2 + \gamma$, with $\gamma > 0$, we need $\Theta(1/\varepsilon^2)$ samples to bound the 2-norm of the error and $\Theta(d/\varepsilon^2)$ to bound the 1-norm, where $d$ is the diagonal's support. Crucially, these scalings coincide with the minimax-optimal sample complexities for classical discrete probability estimation~\cite{waggoner2015}. Hence, we have a method as powerful as cross-node measurements at the price of storing two copies of $\rho$ and implementing local Bell measurements. We also revisit the single-parameter estimation protocol, refining its sample complexity and formalizing an analytical argument for the method's statistical behavior. Lastly, we present numerical simulations to validate the correctness of our newly derived bounds.

\section{Results}

\subsection{Graph states and Bell sampling}

Let us work our way to the protocol by first summarizing the necessary concepts. We will adhere closely to the conventions of the original BSQN paper, but will abstract particularities and introduce some notation to facilitate our discussion. The interested reader should refer to~\cite{wang2025} for a more comprehensive description.

An $n$-qubit \emph{graph state}~\cite{hein2004,hein2006} is characterized by an undirected simple graph $G = (V, E)$, where each qubit corresponds to a vertex $v \in V$ and their entanglement links are described by the edges $(u,v) \in E$. By definition,
\begin{equation}
    \ket{\Phi_G} := \prod_{(u,v) \in E} \text{C}Z_{u,v} \ket{+}^{\otimes |V|}.
\end{equation}

Let $\nu(i)$ be the neighboring set of $i \in V$. Then, $\ket{\Phi_G}$ is a positive eigenvector of $n = |V|$ commuting Pauli product operators given by
\begin{equation}
    K_i := X_i \prod_{j \in \nu(i)} Z_j,
\end{equation}
which comprise the generating set of the graph state's stabilizer group $\mathcal{S}_G = \langle K_1, \dots, K_n \rangle$. The $m$-th stabilizer element $P_m$ is computed by using the binary representation of $m$ as a mask to select which generators to multiply; in other words, $P_m = \prod_{i=1}^n K_i^{m_i}$.

Let $b \in \{0,1\}^n$ be an $n$-bit string and $U_b:= \prod_{i=1}^n Z_i^{b_i}$ an $n$-Pauli operator that introduces phase errors to certain subsystems of a quantum state. Then, from a graph state $\ket{\Phi_G}$, we can define a \emph{graph-state basis} as
\begin{equation}
    \mathcal{G} := \left\{ \ket{\Phi_b} : \ket{\Phi_b} = U_b \ket{\Phi_G} \right\}_{b \in \{0,1\}^n}.
\end{equation}
With this notation, $\ket{\Phi_0} = \ket{\Phi_G}$. We thus parameterize the distributed noisy state $\rho$ with a stochastic vector $\mathbf{r} \in \mathbb{R}^{2^n - 1}$ and a fidelity $F = \braket{\Phi_G | \rho | \Phi_G}$, yielding
\begin{align}
    \label{eq:noise-model}
    \rho &= F \ketbra{\Phi_G}{\Phi_G} + (1 - F) \sum_{b \in \{0,1\}^n \backslash 0^n} r_b \ketbra{\Phi_b}{\Phi_b}\\
    &= \sum_{b \in \{0,1\}^n} a_b \ketbra{\Phi_b}{\Phi_b}.
\end{align}
This representation comes without any loss of generality, since any mixed state can be twirled (via LOCC) into an ensemble of elements of $\mathcal{G}$ while preserving its graph-diagonal entries~\cite{aschauer2005}. In fact, this operation precedes some multipartite distillation protocols~\cite{aschauer2005,kruszynska2006}. Furthermore, if a state $\rho$ indeed has no off-diagonal elements, then $a_b$ can be seen as the probability that the subset of Pauli errors that map $\ket{\Phi_0}$ to $\ket{\Phi_b}$ has occurred~\cite{wang2025}.

Our goal is then to estimate the $2^n$ diagonal entries of $\rho$ in the basis $\mathcal{G}$, which we denote by the vector $\mathbf{a}$. Although the projective measurement $\{\ketbra{\Phi_b}{\Phi_b}\}_b$ achieves minimax-optimality in a local setting~\cite{watrous2018}, its realization in a decentralized manner warrants shared entanglement to reverse the $\text{CZ}_{u,v}$ operations. Designing a protocol that uses auxiliary copies of $\rho$ to apply these gates (and deriving its sample complexity) is beyond the scope of this paper, as we restrict ourselves to local operations.

Let $\mathbf{w}$ comprise the expectation values for all observables in $\mathcal{S}_G$, with entries following the aforementioned ordering of stabilizer elements. It can be shown~\cite{wang2025} that $\mathbf{a}$ is the normalized Walsh--Hadamard transform of $\mathbf{w}$,
\begin{equation}
    \mathbf{a} = \frac{1}{2^n} \mathbf{H}_n \mathbf{w},
    \label{eq:a-w-relation}
\end{equation}
with $(\mathbf{H}_n)_{ij} = h_{ij} = (-1)^{i \cdot j}$. Hence, we now have the equivalent problem of estimating the expectation values $w_i = \Tr(\rho P_i)$ for all $P_i \in \mathcal{S}_G$.

One way to estimate all traces simultaneously in a distributed fashion is through \emph{Bell sampling}~\cite{montanaro2017,hangleiter2024,huang2021}. The method consists of taking two copies of $\rho$ and measuring each corresponding qubit pair in the Bell basis. Therefore, each network node applies operations only in its own set of qubits. The resulting statistics allow us to estimate $|\Tr(\rho P_i)|^2$ for all $4^n$ $n$-Pauli product observables modulo phases at once: if the true discrete probability distribution of the experiment is $\mathbf{m}$, then the values can be computed by applying an unnormalized Walsh--Hamadard transform, $\mathbf{c} = \mathbf{H}_{2n} \mathbf{m}$ (up to deterministic sign corrections). To compute only a subset of operators, we must apply a partial Hadamard matrix $\mathbf{P}$; see supplementary material for a formal argument.

The main drawback of Bell sampling is that we lose all sign information for $\Tr(\rho P)$, so, in theory, additional measurements should be performed to characterize the system completely~\cite{montanaro2017,huang2021}. However, if we are given the promise that the fidelity between $\ket{\Phi_G}$ and $\rho$ is strictly greater than 1/2, then $\Tr(\rho P_i)$ will be positive for all $P_i \in \mathcal{S}_G$~\cite{wang2025}. Under this regime, we can skip the sign computation step and, as a result, consume substantially fewer copies of $\rho$.

\subsection{Bell Sampling for Quantum Networks}

The main protocol is formally presented in \autoref{protocol:bsqn}. We stress that proper ordering of the stabilizer elements is essential to ensure its intended behavior.

The discussion so far has overlooked a significant issue: an $\varepsilon$-close estimate of $\mathbf{a}$ does not necessarily imply a \emph{valid} one; indeed, $\hat{\mathbf{a}}$ might not describe a discrete probability distribution. This can be easily rectified by computing the Euclidean projection of $\hat{\mathbf{a}}$ onto the probability simplex, as specified in Step 6 of \autoref{protocol:bsqn}. There are myriad ways to do so, and the choice ultimately depends on the learner's computational requirements~\cite{blondel2014}. Regardless of the chosen method, the solution exists and is unique~\cite{wang2013}. Furthermore, this procedure cannot increase the distance between estimate and target, since $\mathbf{a}$ belongs to this set~\cite{heinz2017}. We note that this step is not present in BSQN's original formulation.

\begin{algorithm}[H]
    \caption{Bell Sampling for Quantum Networks}
    \label{protocol:bsqn}
    \begin{algorithmic}[1]
        \Require $N$ i.i.d.\ pairs of a state $\rho$, where $\braket{\Phi_G | \rho | \Phi_G} > 1/2$.
        \Ensure A $2^n$-dimensional array $\tilde{\mathbf{a}}$, an estimate of the diagonal elements of $\rho$.
        \State Perform Bell sampling as a local subroutine $N$ times, one for each pair $\rho \otimes \rho$, and send outcomes to a learner.
        \State Estimate the discrete probability of outcomes $\hat{\mathbf{m}}$.
        \State Use $\hat{\mathbf{m}}$ to estimate $\hat{\mathbf{c}}$, the vector of squared expectation values $|\Tr(\rho P_i)|^2$ for all $P_i \in \mathcal{S}_G$.
        \State Compute $\hat{\mathbf{w}}$, the element-wise square root of $\hat{\mathbf{c}}$. Lower-clip estimates at zero beforehand to avoid numerical errors.
        \State Apply a Walsh--Hadamard transform with normalization factor of $2^n$ to $\hat{\mathbf{w}}$, yielding $\hat{\mathbf{a}}$.
        \State Project $\hat{\mathbf{a}}$ onto the probability simplex with respect to the Euclidean norm.
    \end{algorithmic}
\end{algorithm}

\subsection{Optimal sample complexity}

Before evaluating the protocol's sample complexity, we first define the minimum value a stabilizer element $w_i$ can attain, which we shall call $w_*$. Direct calculation using \autoref{eq:noise-model} tells us that
\begin{equation}
    w_* := \min_{P_i \in \mathcal{S}_G} \Tr(\rho P_i)  \ge 2F - 1.
\end{equation}
Moreover, under the assumption that $F > 1/2$, we have that $w_* \in (0, 1]$, regardless of the underlying noise profile. With this definition, we can finally state this paper's main contribution, a bound on the 2-norm of the error vector $\Delta \mathbf{a} = \mathbf{a} - \tilde{\mathbf{a}}$ based on the number of copies of $\rho$ consumed.

\begin{restatable}{theorem}{upperboundtwonorm}
\label{thm:upperboundtwonorm}%
    With probability at least $1-\delta$, the vector $\mathbf{a}$ of graph-diagonal elements of $\rho$ can be learned with LOCC such that $\| \Delta \mathbf{a}\|_2 \le \varepsilon$ using $N = \bigO(\log(1/\delta)/(w_*^2\varepsilon^2))$ samples. For $w_*$ bounded below by a nonzero constant, this bound is tight.
\end{restatable}

All proofs are deferred to the supplementary material. The dimension-independence comes from the fact that the Walsh--Hadamard transform allows for an equivalent, more relaxed condition for the error norm of $\hat{\mathbf{w}}$. Additionally, the improvement on the precision is obtained through the promise of $F > 1/2$. However, note that our statistical assumptions cannot bypass the requirements of a classical discrete distribution learning task: the folklore bound of $\Theta(1/\varepsilon^2)$ also assumes i.i.d.\ samples~\cite{waggoner2015}, and, even if we knew $F$ exactly, we would still have to learn the $2^{n}-1$ entries of $\mathbf{r}$.

\autoref{thm:upperboundtwonorm} guarantees that every element in $\tilde{\mathbf{a}}$ will be correct up to precision $\varepsilon$, since $\| \Delta \mathbf{a} \|_\infty \le \| \Delta \mathbf{a} \|_2$. Still, we can promptly adjust it to the 1-norm of $\Delta \mathbf{a}$, which is proportional to the trace distance between an estimate $\sigma = \mathrm{diag}(\tilde{\mathbf{a}})$ and the incoherent state $\rho$~\cite{anshu2024}. In this case, the complexity grows linearly with the support of $\mathbf{a}$, which we denote as $d$. Equivalently, $d$ is the rank of $\rho$ after the twirling procedure.

\begin{restatable}{theorem}{upperboundonenorm}
\label{thm:upperboundonenorm}%
    With probability at least $1-\delta$, a graph-diagonal state $\rho$ of rank $d$ can be learned with LOCC up to a trace distance of $\varepsilon$ using $N = \bigO(d\log(1/\delta)/(w_*^2\varepsilon^2))$ samples. For fixed confidence $\delta$ and $w_*$ bounded below by a nonzero constant, this bound is tight.
\end{restatable}

The main argument comes from the projection of $\hat{\mathbf{a}}$ onto the probability simplex, which allows us to bound the 1-norm of $\Delta \mathbf{a}$ to at most $2\sqrt{d} \| \Delta \mathbf{a} \|_2$ and to propagate $1/\sqrt{d}$ throughout the proof. The tightness comes from the same reasoning as \autoref{thm:upperboundtwonorm}.

\subsection{Single-parameter estimation}

Although resource-efficient, the protocol is nevertheless hampered by its exponential time and space complexities, as $\mathbf{a}$ has dimension $2^n$ and a fast Walsh--Hadamard transform requires $\bigO(n2^n)$ operations~\cite{fino1976}. We can ameliorate these requirements by estimating only certain diagonal entries using few stabilizer elements, as also proposed in~\cite{wang2025}. The algorithm, which we call the single-parameter estimation protocol to differentiate it from BSQN, is formally described in \autoref{protocol:random-sampling}.

\begin{algorithm}[H]
    \caption{Single-parameter estimation with BSQN}
    \label{protocol:random-sampling}
    \begin{algorithmic}[1]
        \Require $N$ i.i.d.\ pairs of a state $\rho$, where $\braket{\Phi_G | \rho | \Phi_G} > 1/2$.
        \Ensure A real number $\tilde{a}_b$, an estimate of the $b$-th diagonal element of $\rho$.
        \State Sample $M$ stabilizers (with replacement) from $\mathcal{S}_G$ uniformly at random.
        \State Perform Bell sampling as a local subroutine $N$ times, one for each pair $\rho \otimes \rho$, and send outcomes to a learner.
        \State For each sampled stabilizer, estimate $\Tr(\rho P_i)$ using the same techniques as Steps 3 and 4 of \autoref{protocol:bsqn}.
        \State Sum the estimated outcomes, considering the signs of the $b$-th row of $\mathbf{H}_n$, and divide the result by $M$.
        \State Lower-clip the final outcome at zero if necessary.
    \end{algorithmic}
\end{algorithm}

The core idea of the method is that an element $a_b$ is the dot product of $\mathbf{w}$ with the $b$-th row of the normalized Hadamard matrix,
\begin{equation}
    a_b = \frac{1}{2^n} \mathbf{h}^T_b \mathbf{w}.
\end{equation}
This relation can be interpreted as the expectation value of a random variable $\mathcal{A}_b := \{ h_{bi} w_i, 2^{-n} \}$, which we can estimate via an unbiased estimator $A_b$ that uses $M$ samples of $\mathcal{A}_b$. In practice, however, we have an estimate of $\mathbf{w}$, and so the random variable and estimator will be given by $\hat{\mathcal{A}}_b := \{ h_{bi} \hat{w}_i, 2^{-n} \}$ and $\hat{A}_b$, respectively. Hence, we compute an estimate of an estimate.

Note that the $M$ stabilizer elements are sampled before the parties perform the $N$ Bell sampling rounds; this way, the measurement outcomes can be streamed to the learner, who updates expectation values incrementally. Additionally, because $a_b \ge 0$, lower-clipping the estimate at zero can only decrease or preserve the estimation error.

With the results from \autoref{thm:upperboundtwonorm}, computing the resource complexity of this method is straightforward.

\begin{restatable}{theorem}{upperboundrandomsampling}
\label{thm:upperboundrandomsampling}%
    Suppose a learner has access to a classical memory that can store and process at most $M = \bigO(\log(1/\delta)/\varepsilon^2)$ stabilizer measurement settings. With probability at least $1 - 2\delta$, an element of $\mathbf{a}$ can be learned with LOCC up to an absolute error of $2\varepsilon$ using $N = \bigO(\log(1/\delta)/(w_*^2\varepsilon^2))$ samples.
\end{restatable}

The proof relies on decomposing $2\varepsilon$ into two additive errors---one for each estimator---that can be made arbitrarily small. Notably, direct fidelity estimation~\cite{flammia2011} matches this sample complexity and requires no quantum memory or Bell measurements. However, we do not present \autoref{protocol:random-sampling} as an improved alternative; it is simply a lightweight version of BSQN that can estimate a diagonal entry using the same measurement setup.

\subsection{Statistical analysis}

Now, how do we expect \autoref{protocol:random-sampling} to perform as we vary the sampling parameters? While \autoref{thm:upperboundrandomsampling} provides a general upper bound on the error probability, it gives us no heuristic on how to fine-tune $N$ and $M$ to improve the estimate quality. This can be remedied by a deeper analysis of the estimator's statistical properties. In the following, $B$ and $S$ denote the Bell sampling experiment and the random stabilizer sampling, respectively.

Consider that we want to learn $a_b$. Let $\hat{a}_b$ be the estimate computed with all $2^n$ stabilizer elements, and $\tilde{a}_b$ be the protocol's estimate. Ignoring the clipping operation for simplicity, our estimator is unbiased overall, since $\E_B[\E_S[\tilde{a}_b \mid B]] = \E_B[\hat{a}_b] = a_b$. Moreover, for a given set of Bell sampling statistics, the conditional population variance of $\hat{\mathcal{A}}_b$ will be given by $\Var[\hat{\mathcal{A}_b} \mid B]$, making the estimate's conditional variance $\Var_S[\tilde{a}_b \mid B] = \Var[\hat{\mathcal{A}_b} \mid B]/M$. Therefore, the law of total variance tells us
\begin{equation}
    \Var[\tilde{a}_b] = \frac{\E_B[\Var[\hat{\mathcal{A}_b} \mid B]]}{M} + \Var_B[\hat{a}_b].
    \label{eq:variance-estimate}
\end{equation}
This equation gives good intuition on the protocol's behavior: if we sample more stabilizer elements without consuming more copies of $\rho$, the variance converges to $\Var_B[\hat{a}_b]$, leaving the protocol with a conditional bias of $(a_b - \hat{a}_b)$ for the given measurement statistics.

\begin{figure}
    \centering
    \includegraphics{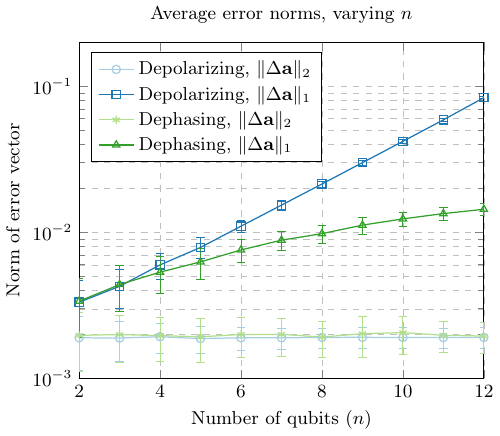}
    \caption{Norms of $\Delta \mathbf{a}$ as functions of the graph size $n$, for complete graph states with $F = 0.7$ and for two different noise profiles. Each data point is the average of 100 trials (plus--minus one standard deviation), and each trial consumed $N = 10^5$ pairs of $\rho$. The logarithmic scale is used to illustrate the exponential growth of the 1-norm.}
    \label{fig:error-norms}
\end{figure}

\begin{figure}
    \centering
    \includegraphics{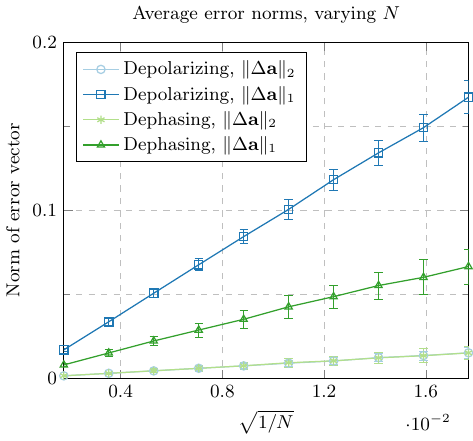}
    \caption{Norms of $\Delta \mathbf{a}$ as functions of the reciprocal square root of the number of consumed pairs, for an 8-node complete graph state with $F = 0.7$. Once again, each data point is the average of 100 trials (plus--minus one standard deviation).}
    \label{fig:sqrt-inv-n}
\end{figure}

\begin{figure*}
    \centering
    \includegraphics{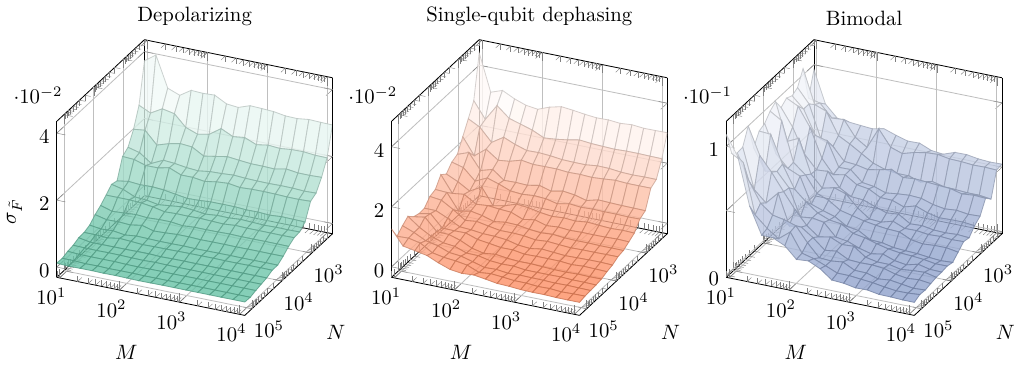}
    \caption{Estimator precision for the single-parameter estimation protocol as a bivariate function of the number of stabilizer elements ($M$) and pairs consumed ($N$). Following a setup similar to~\cite{wang2025}, we apply one of three error models to a complete 40-qubit graph state, yielding a mixed state with fidelity $F = 0.53$. For each $(M, N)$ pair, we simulate the entire protocol 50 times (by generating new Bell measurements and sampled stabilizer elements) to compute the standard deviation of $\tilde{F}$.}
    \label{fig:single-parameter}
\end{figure*}

Conversely, by letting $N \to \infty$, we have $\mathcal{A}_b$ exactly and the variance depends on the distribution of stabilizer elements. For example, if all outcomes $h_{bi}w_i$ were identical, then $\Var[{\mathcal{A}_b}] = 0$ and we could estimate $a_b$ with a single stabilizer element. To quantify these inherent fluctuations among outcomes, we can compute the population variance of $\mathcal{A}_b$. \autoref{eq:a-w-relation} tells us that $\mathbf{w} = \mathbf{H}_n \mathbf{a}$ and
\begin{equation}
    \sigma_{\mathcal{A}_b}^2 = \E[\mathcal{A}_b^2] - \E[\mathcal{A}_b]^2 = \sum_{k \in \{0,1\}^n \backslash b} a_k^2,
    \label{eq:population-variance}
\end{equation}
where we use the relation $\E[\mathcal{A}_b^2] = 2^{-n}\|\mathbf{w} \|_2^2 = \|\mathbf{a}\|_2^2$. Hence, the population variance depends on (the noise profile of) the coefficient we want to estimate.

As a concrete example, consider the estimation of the fidelity $F = a_0$. The variance in this case will be
\begin{equation}
    \sigma_{\mathcal{A}_0}^2 = (1 - F)^2 \sum_{b \in \{0,1\}^n \backslash 0^n}  r_b^2.
\end{equation}
Under the constraints $\sum r_b = 1$ and $r_b \ge 0\ \forall\ b$, the vector $\mathbf{r}$ that minimizes the population variance is the one where $r_b =1/(2^n - 1)$ for all $b \ne 0$, which corresponds to the depolarizing noise channel. Likewise, the vectors that maximize $\sigma_{\mathcal{A}_0}^2$ will be those with $r_b = 1$ for a single $b \ne 0$, which are all equivalent to a bimodal noise channel. These two noise profiles thus configure two extremes: apart from the trivial identity channel, the depolarizing channel is optimal in the sense that virtually all of its elements are equal (with exception of $w_0 = 1$); conversely, half of the entries of $\mathbf{w}$ in the bimodal channel will be $1$, and the other half will be $w_*$, so errors arise from having an unbalanced choice of values. All other noise profiles fall somewhere in between these two edge cases.

\subsection{Numerical simulations}

We can validate the complexity bounds using the same framework as in the original BSQN paper~\cite{wang2025}, implemented with the stabilizer circuit simulator Stim~\cite{gidney2021stim}. The simplex projection step, which was not present in the original implementation, was performed with the sorting algorithm from~\cite{blondel2014}. Alongside the previously mentioned noise profiles, we also consider the single-qubit dephasing channel with a dephasing parameter $p \in [0,1]$, in which $F = (1 - p)^n$ and $r_b = p^h (1 - p)^{n - h}/(1 - F)$ for $b \ne 0$, with $h=\mathrm{wt}(b)$ being the Hamming weight of $b$.

\autoref{fig:error-norms} shows the average norms for the error vector $\Delta \mathbf{a}$ as a function of the graph size $n$, for the depolarizing and dephasing noises. Consistent with \autoref{thm:upperboundtwonorm}, the 2-norm remains constant in both cases. However, the dephasing channel presents better 1-norm scaling when compared to the depolarizing model, which is closely related with \autoref{thm:upperboundonenorm}: although both profiles have full diagonal support, the former has most of its probability mass concentrated around a subset of entries, and can be viewed as having an approximately sparse profile; for sufficiently small tail mass, its effective support can be considerable smaller, allowing for better scaling. Additionally, \autoref{fig:sqrt-inv-n} illustrates a linear relation between the error norms and $\sqrt{1/N}$ for all cases, which follows the improved $\varepsilon^{-2}$ relation.

Regarding the single-parameter estimation protocol, \autoref{fig:single-parameter} corroborates its statistical behavior as we compute the standard deviation of an estimate $\tilde{F}$ while varying both $M$ and $N$. As expected, for all error models considered, the standard deviation converges to that of $\hat{F}$ as we increase only the number of stabilizer elements. Moreover, increasing $N$ while keeping $M$ constant significantly improves precision for the depolarizing model, but not for the bimodal channel. This is consistent with \autoref{eq:variance-estimate} and \autoref{eq:population-variance}, as the Bell sampling variance $\Var_B[\hat{a}_b]$ vanishes and we fall into the ideal case of having $\mathcal{A}_b$ exactly. Naturally, the single-qubit dephasing model is an intermediate case of the two.

\section{Discussion}

We have revisited the Bell Sampling for Quantum Networks protocol, improving its complexity bounds and presenting a formal argument for the behavior of the single-parameter estimation protocol. We reiterate its practicality for near-and long-term scenarios, given its miximax optimality in operationally relevant regimes. Next steps include investigating whether any of the protocol's assumptions can be lifted, or exploring other estimation methods. For instance, BSQN relies on Bell sampling, so quantum memory and Bell measurements are a must, but could it still work under a non-i.i.d.\ regime? Moreover, could we leverage any properties of graph states that would allow us to efficiently apply the protocol when $F \le 1/2$? More crucially, is sample optimality for learning $\mathbf{a}$ even possible in a memory-free scenario?

Finally, although we have focused solely on diagonal estimation of graph states, the protocol could be applied to other characterization tasks as well. It has been shown that Bell sampling can be used to efficiently estimate the average gate fidelity of any quantum circuit~\cite{hangleiter2024}; however, since any stabilizer state is local-Clifford equivalent to a graph state~\cite{vandennest2004}, one could estimate the entire Pauli noise profile of an imperfect Clifford gate with a BSQN-like algorithm. The protocol remains relevant even in a local setting, since a gate-invariant setup would greatly simplify operability while still guaranteeing optimal performance. Unfortunately, Bell sampling by itself is not resilient against state preparation and measurement (SPAM) errors. However, recent work in entanglement-assisted process tomography comprises error-mitigated constructions~\cite{xue2022,wu2025,seif2026}, so one possible lead is investigating the feasibility of using BSQN in such configurations. In the end, different contexts will require different tools, and BSQN can drastically optimize the learning of quantum systems under the right circumstances.

\section{Data availability}

Source code, notebooks, and numerical results for all simulations conducted in this study are available at the \texttt{main} branch of the following GitHub repository (commit 675c77a): \url{https://github.com/matheusMoreno/bell-sampling-for-quantum-networks}.

\section{Acknowledgments}

This work was supported by the JST Moonshot R\&D program under Grants JPMJMS256K and MEXT Q-LEAP Grant No.~JPMXS0118069605. D.E. acknowledges support from Japan’s Council for Science, Technology and Innovation (CSTI) through the Cross-ministerial Strategic Innovation Promotion Program (SIP), “Promoting the application of advanced quantum technology platforms to social issues” (Grant No. JPJ012367), JST ASPIRE (Grant No. JPMJAP25A3). M.M. acknowledges support from the Quantum Information Center Sorbonne and Sorbonne University's mobility funding.

\section{Author contributions}

M.M. derived the main results, conducted the simulations, and wrote the manuscript. A.S. supervised the work. All authors discussed the results and reviewed the manuscript.

\section{Competing Interests}

The authors declare no competing interests.

\section{Disclosure of LLM Usage}

The first draft of this manuscript, its figures, and all associated source code were done by humans. For \autoref{thm:upperboundtwonorm}'s proof, the authors used Google's Gemini 3.1 Pro Extended to investigate candidate concentration bounds and tighter vector inequalities; all nontrivial relationships in the final derivation were cross-checked and properly referenced. After completing the first draft, the authors used OpenAI's ChatGPT Astra as ``reviewer zero'' to polish it, applying the accepted suggestions---mostly wording, proof gaps, and incomplete definitions---in the text themselves.

\bibliography{references}

\clearpage
\appendix
\section{SUPPLEMENTARY MATERIAL}

\subsection{Bell sampling of Pauli products as a Walsh--Hadamard transform}

We show how to represent the computation of $|\Tr(\rho P_i)|^2$ for any subset of $n$-Pauli operators with Bell sampling as a (partial) Walsh--Hadamard transform of the discrete probability distribution of outcomes.

Let $\mathcal{P}_n^+ := \{I, Z, X, Y \}^{\otimes n}$ be the set of $n$-Pauli product operators modulo phases. Since every pair $P,P' \in \mathcal{P}_n^+$ either commutes or anticommutes, $[P \otimes P,P' \otimes P']$ is always zero, which implies we can measure all operators $P \otimes P$ simultaneously. Furthermore, in the Bell basis we can unambiguously infer the observed values of $I \otimes I$, $X \otimes X$, $Z \otimes Z$, and $Y \otimes Y$ given a two-bit outcome. Therefore, the expected value for each operator will be $\Tr[(P \otimes P)(\rho \otimes \rho)] = |\Tr(\rho P_i)|^2$.

For the simplest possible case of two copies of a single-qubit system, the relationship between an outcome and the eigenvalue of $P \otimes P$ is given by
\begingroup
\renewcommand{\arraystretch}{1.5}
\begin{equation}
    \begin{aligned}[b]
         &\phantom{iiiiiiiiiiiiii}
         \begingroup
         \setlength{\arraycolsep}{7pt}
         \begin{matrix}
            \ket{\Phi^+} & \ket{\Phi^-} & \ket{\Psi^+} & \ket{\Psi^-}
        \end{matrix}
        \endgroup\\
        &\begin{array}{r}
            I \otimes I \\
            X \otimes X \\
            Z \otimes Z \\
            -Y \otimes Y \\
        \end{array}
        \begingroup
        \setlength{\arraycolsep}{11pt}
        \begin{bmatrix}
            +1 & +1 & +1 & +1 \\
            +1 & -1 & +1 & -1 \\
            +1 & +1 & -1 & -1 \\
            +1 & -1 & -1 & +1
            \end{bmatrix} = \mathbf{H}_2.
        \endgroup
    \end{aligned}
\end{equation}
\endgroup
If the probability of outcomes for this experiment is $\mathbf{m} \in \mathbb{R}^4$, then the average outcome for all observables can be computed as $\mathbf{c} = \mathbf{H}_2 \mathbf{m}$. Note the minus sign in $-Y \otimes Y$ to have a canonical Hadamard matrix; therefore, the computed expectation value will be $-|\Tr(\rho Y)|^2$, which can nevertheless be corrected to $|\Tr(\rho Y)|^2$ deterministically.

This result can be generalized to multipartite systems by noting that any $P \otimes P$ is equivalent to $\bigotimes \sigma_j \otimes \sigma_{j+n}$ up to a reordering. For example, the operator $Z_1X_2I_3$ corresponds to the row $Z_1X_2I_3Z_4X_5I_6$, which is equivalent to $Z_1Z_4X_2X_5I_3I_6$. Since each Bell measurement is described by a $\mathbf{H}_2$ matrix and the outcome is given by their product, we can compute all possible $2^{2n} \times 2^{2n}$ eigenvalues by chaining tensor products,
\begin{equation}
    \bigotimes_{i=1}^n \mathbf{H}_2 = \mathbf{H}_{2n}.
\end{equation}
We now have a $2^{2n}$-dimensional discrete probability of outcomes $\mathbf{m}$ and $\mathbf{c} = \mathbf{H}_{2n} \mathbf{m}$. If we select only the $2^n$ rows associated to the stabilizers of the graph state, we have a partial Hadamard matrix $\mathbf{P}$ instead. In this case, no sign correction is needed: all stabilizer elements of a graph state have an even number of $Y$ operators, so their corresponding entries in $\mathbf{P}$ will not suffer phase flips.

\subsection{Proof of \autoref{thm:upperboundtwonorm}}

\upperboundtwonorm*

\begin{proof}
    This proof is tackled from two different fronts. First, we will backtrack through the protocol's steps to derive a sufficient condition for $\| \Delta \mathbf{a}\|_2 \le \varepsilon$ in terms of intermediate estimates. Then, we will show how to attain this requirement with arbitrarily high probability.

    As we have seen, the final step of the algorithm is to project the estimate onto the probability simplex. Because this set is closed and convex, the Euclidean projection of $\hat{\mathbf{a}}$ onto the simplex will either preserve or shrink the norm of the error vector~\cite{heinz2017}. Hence, having $\| \mathbf{a} - \hat{\mathbf{a}} \|_2 \le \varepsilon$ prior to the projection is a sufficient condition for $\| \Delta \mathbf{a} \|_2 \le \varepsilon$.

    The previous step is to apply a Walsh--Hadamard transform with a normalization factor of $2^n$ to the $\mathbf{w}$, yielding $\mathbf{a} = 2^{-n}\mathbf{H}_n\mathbf{w}$. Therefore, $ (\mathbf{a} - \hat{\mathbf{a}})= 2^{-n}\mathbf{H}_n\Delta\mathbf{w}$ and
    \begin{gather}
            \| \mathbf{a} - \hat{\mathbf{a}} \|_2 = \| \frac{1}{2^n} \mathbf{H}_n \Delta \mathbf{w}\|_2 = \frac{1}{\sqrt{2^{n}}} \| \Delta \mathbf{w}\|_2 \leq \varepsilon\\ \impliedby \| \Delta \mathbf{w}\|_2 \leq \varepsilon\sqrt{2^n}.
    \end{gather}

    Each $\hat{w}_i$ is computed by applying the square root to the estimated average outcome $\hat{c}_i$ (after lower clipping the result at zero). Using the equality $|x - y| |x + y| = |x^2 - y^2|$, we find the relation
    \begin{gather}
        |w_i - \hat{w}_i| = \frac{|c_i -\max(0,\hat{c}_i)|}{|w_i + \hat{w}_i|} \le \frac{|c_i - \hat{c}_i|}{|w_i + \hat{w}_i|}
        \\ \implies \| \Delta\mathbf{w} \|_2^2 \le \sum_{i=0}^{2^n - 1} \frac{|\Delta c_i|^2}{|w_i + \hat{w}_i|^2},
    \end{gather}
    which can be upper bounded with respect to $\| \Delta \mathbf{c}\|_2^2$ by considering the minimum denominator value,
    \begin{equation}
        \| \Delta\mathbf{w} \|_2^2 \le \frac{1}{\min_i |w_i + \hat{w}_i|^2} \| \Delta \mathbf{c} \|_2^2.
    \end{equation}
    Because $\hat{w}_i$ is nonnegative, $\min_i|w_i + \hat{w}_i|^2 \ge \min_i |w_i|^2 = w_*^2$ and we find the sufficient condition
    \begin{equation}
        \| \Delta \mathbf{w} \|_2 \le \frac{1}{w_*} \| \Delta \mathbf{c} \|_2 \le \varepsilon \sqrt{2^n} \impliedby \| \Delta \mathbf{c} \|_2 \le w_* \varepsilon \sqrt{2^n}.
        \label{eq:delta-c-inequality}
    \end{equation}

    Our goal now is to show that we can achieve~\autoref{eq:delta-c-inequality} with high probability. To do so, we must understand what happens when we compute the estimates $\hat{c}_i$ using the Bell sampling statistics.

    Behind all of its post-processing layers, the fundamental step of the protocol is to estimate a discrete probability distribution $\mathbf{m} \in \mathbb{R}^{2^{2n}}$ using $N$ measurement outcomes of the type $\beta \in \{0,1\}^{2n}$, such that $m_{\beta} = \Pr(\beta)$. The most straightforward approach to do so is to compute the empirical frequency of each $\beta$: if $\mathcal{B}$ is the multiset of bit strings observed in the experiment, with $|\mathcal{B}| = N$, then
    \begin{equation}
        \hat{m}_\beta = \frac{\left|\{x \in \mathcal{B} : x = \beta\}\right|}{N}.
    \end{equation}

    Let $\mathbf{x}_j \in \{0,1\}^{2^{2n}}$ be the one-hot encoding for the $j$-th sample, with $x_{\beta_j} = 1$ and $x_k = 0$ elsewhere. Note that $\mathbf{x}_j$ is a random vector and $\{\mathbf{x}_j\}_{j=1}^N$ forms an i.i.d. set. Moreover, let $\mathbf{P}$ be a partial Hadamard matrix that maps each $\beta$ to the corresponding stabilizer outcomes. We can write our estimators for $\mathbf{m}$ and $\mathbf{c}$ as
    \begin{equation}
        \hat{\mathbf{m}} = \frac{1}{N} \sum_{j=1}^N \mathbf{x}_j,\quad \hat{\mathbf{c}} = \mathbf{P} \hat{\mathbf{m}} = \frac{1}{N} \sum_{j=1}^N \mathbf{P} \mathbf{x}_j.
        \label{eq:chat-vector-def}
    \end{equation}
    In particular, if we denote the $i$-th row of $\mathbf{P}$ as $\mathbf{p}_i^T$, we have that the $i$-th element of $\hat{\mathbf{c}}$ is given by
    \begin{equation}
        \hat{c}_i =\frac{1}{N}\sum_{j=1}^N \mathbf{p}_i^T \mathbf{x}_j = \frac{1}{N} \sum_{j=1}^N Y_{ij},
    \end{equation}
    where $Y_{ij} \in \{-1,1\}$ is a discrete random variable. Informally, $Y_{ij} = \mathbf{p}_i^T \mathbf{x}_j$ ``extracts'' the $\beta_j$-th element of $\mathbf{p}_i^T$. This estimator is unbiased, meaning $\E[\hat{c}_i] = c_i$ and thus
    \begin{equation}
        \Var[\hat{c}_i] = \E[(\hat{c}_i - c_i)^2] = \E[(\Delta c_i)^2].
    \end{equation}
    Naturally, $\Delta c_i$ is also a random variable, and its average and variance are given by
    \begin{gather}
        \E[\Delta c_i] = c_i - \E[\hat{c}_i] = 0,\\
        \label{eq:same-variance}
        \Var[\Delta c_i] = \E[(\Delta c_i - 0)^2] = \E[(\Delta c_i)^2] = \Var[\hat{c}_i].
    \end{gather}
    Following \autoref{eq:same-variance}, $\sigma_i^2$ will now refer to both variances.

    Since $Y_{ij}$ is either $-1$ or $+1$, we have that $\Var[Y_{ij}] = \E[Y_{ij}^2] - \E[Y_{ij}]^2 = 1 - c_i^2$. Moreover, $\{Y_{ij}\}_{j=1}^N$ also forms an i.i.d.\ set, so the variance of their sum is equal to the sum of their variances. Therefore,
    \begin{equation}
        \label{eq:single-variance-bound}
        \sigma_i^2 = \Var\left[\frac{1}{N} \sum_{j=1}^N Y_{ij} \right] = \frac{1}{N^2} \sum_{j=1}^N \Var[Y_{ij}] = \frac{1 - c_i^2}{N}.
    \end{equation}

    With \autoref{eq:single-variance-bound}, we can compute the expectation value of $\| \Delta \mathbf{c} \|_2^2$,
    \begin{align}
        \E[\| \Delta \mathbf{c} \|_2^2] &= \E\left[ \sum_{i=0}^{2^n - 1} (\Delta c_i)^2 \right]\\ &= \sum_{i=0}^{2^n - 1} \E[(\Delta c_i)^2] = \sum_{i=0}^{2^n - 1} \sigma_{i}^2\\ &= \frac{2^n - \| \mathbf{c} \|_2^2}{N} < \frac{2^n}{N}.
    \end{align}
    This last equation perfectly encapsulates Bell sampling's behavior: with a target state, all relevant outcomes are $+1$, and the error vector vanishes. On the other extreme, a maximally mixed state has $\E[\| \Delta \mathbf{c} \|_2^2] =(2^n - 1)/N$. Nevertheless, in the following, we use the fact that $\| \mathbf{c}\|_2^2 \le 2^n$ to drop $\| \mathbf{c}\|_2^2/2^n$ altogether; this omission does not affect the final result and simplifies the derivation.
    
    We can use Jensen's inequality~\cite{jensen1906} to find a bound in the expectation value of $\| \Delta \mathbf{c} \|_2$,
    \begin{equation}
        \label{eq:maximum-expectation-value}
        \E[\| \Delta \mathbf{c} \|_2]^2 \le \E[\| \Delta \mathbf{c} \|_2^2] \implies \E[\| \Delta \mathbf{c} \|_2] \le \sqrt{\frac{2^n}{N}}.
    \end{equation}

    In this final stretch, we will use McDiarmid's inequality~\cite{mcdiarmid1989,boucheron2013} to concentrate $\| \Delta \mathbf{c} \|_2$ below our desired average. First, note that $f(\mathbf{x}_1,\ldots,\mathbf{x}_N) = \| \Delta \mathbf{c} \|_2$ naturally satisfies the bounded differences condition: since we are working with bounded random variables, if we change one variable while keeping everything else fixed, the maximum change in value will be bounded,
    \begin{equation}
        |f(\mathbf{x}_1, \ldots,\mathbf{x}_j,\ldots,\mathbf{x}_N) - f(\mathbf{x}_1, \ldots,\mathbf{x}_j',\ldots,\mathbf{x}_N)| \le b_{j}.
    \end{equation}

    Let $\Delta \mathbf{c}$ be the original vector outcome and $\Delta \mathbf{c}'$ the one with a single trial modified. The reverse triangle inequality tells us that
    \begin{equation}
        \left| \| \Delta \mathbf{c} \|_2 - \| \Delta \mathbf{c}' \|_2 \right| \le \| \Delta \mathbf{c} - \Delta \mathbf{c}' \|_2.
    \end{equation}
    Expanding $\Delta \mathbf{c}$ and $\Delta \mathbf{c}'$ by using the definition of $\mathbf{\hat{c}}$ as given by \autoref{eq:chat-vector-def}, we find
    \begin{equation}
        \| \Delta \mathbf{c} - \Delta \mathbf{c}' \|_2 = \frac{1}{N} \| \mathbf{P}\mathbf{x}_j- \mathbf{P}\mathbf{x}_j' \|_2.
    \end{equation}
    Since $\mathbf{P}\mathbf{x}_j \in \{-1, 1\}^{2^n}$, the 2-norm will be maximized when the two vectors are opposite, meaning
    \begin{gather}
        \frac{1}{N} \| \mathbf{P}\mathbf{x}_j- \mathbf{P}\mathbf{x}_j' \|_2 \le \frac{1}{N} \sqrt{\sum_{i=1}^{2^n} (2)^2}\\
        \implies b_j = \frac{2 \sqrt{2^n}}{N}\ \forall\ j \in \{1, 2,\ldots,N\}.
        \label{eq:lipschitz-constant}
    \end{gather}

    Using McDiarmid's inequality with \autoref{eq:maximum-expectation-value} and \autoref{eq:lipschitz-constant}'s upper bounds,
    \begin{equation}
        \Pr\left(\| \Delta \mathbf{c} \|_2 \ge  \sqrt{\frac{2^n }{N}} + r \right) \le \exp \left( -
        \frac{Nr^2}{2^{n+1}}\right).
    \end{equation}
    Let us equate this upper bound as being our worst-case probability $\delta$,
    \begin{equation}
        \delta = \exp \left( -
        \frac{N r^2}{2^{n+1}}\right) \implies r = \sqrt{\frac{2^{n+1} \log(1/\delta)}{N}}.
    \end{equation}
    This means that, with failure probability of at most $\delta$,
    \begin{align}
        \| \Delta \mathbf{c} \|_2 &\le r + \sqrt{\frac{2^n}{N}}\\&\le \sqrt{\frac{2^{n+1} \log(1/\delta)}{N}} + \sqrt{\frac{2^n }{N}},
        \label{eq:delta-c-requirement}
    \end{align}
    Finally, we equate the right-hand side of \autoref{eq:delta-c-requirement} with our requirement of $w_*\varepsilon \sqrt{2^n}$, finding out that
    \begin{gather}
        \sqrt{\frac{2^{n+1} \log(1/\delta)}{N}} + \sqrt{\frac{2^n}{N}} = w_*\varepsilon \sqrt{2^n}\\ \implies N = \frac{(\sqrt{2 \log(1/\delta)} + 1)^2}{w_*^2\varepsilon^2}.
    \end{gather}
    Hence, using $N = \bigO(\log(1/\delta)/(w_*^2\varepsilon^2))$ pairs of $\rho$, we will have with probability at least $1 - \delta$ that $\| \Delta \mathbf{c} \|_2 \le w_*\varepsilon \sqrt{2^n}$, which will imply in $\| \Delta \mathbf{a} \|_2 \le \varepsilon$.

    Now, assume $w_*$ is lower bounded by a nonzero constant, so that the bound simplifies to $N = \bigO(\log(1/\delta)/\varepsilon^2)$. A collective measurement in the basis $\mathcal{G}$ allows us to estimate $\mathbf{a}$ directly, reducing the problem to distribution learning. With no prior knowledge of $\rho$ besides $F > 1/2$, we need $\Omega(\log(1/\delta)/\varepsilon^2)$ samples just to learn $F$~\cite{boucheron2013}. Thus, if $w_* = \Omega(1)$, then $N = \Theta(\log(1/\delta)/\varepsilon^2)$ and the protocol is minimax-optimal in $\varepsilon$ and $\delta$.
\end{proof}

\subsection{Proof of \autoref{thm:upperboundonenorm}}
\label{appendix:proof-theorem-2}

\upperboundonenorm*

\begin{proof}
    As defined in the main text, let $\sigma = \text{diag}(\tilde{\mathbf{a}})$. We now want $T(\rho, \sigma) = 2^{-1} \| \Delta \mathbf{a}\|_1 \le \varepsilon$. This proof relies on projecting $\hat{\mathbf{a}}$ onto the probability simplex.

    Because $\mathbf{a}$ and $\tilde{\mathbf{a}}$ are both probability distributions, $\sum(a_i - \tilde{a}_i) = 0$. Let us split this sum into two cases: when $a_i - \tilde{a}_i \ge 0$, and when $a_i - \tilde{a}_i < 0$, yielding
    \begin{equation}
        \sum_{a_i \ge \tilde{a}_i} (a_i - \tilde{a}_i) = \sum_{a_i < \tilde{a}_i} (\tilde{a}_i - a_i).
    \end{equation}
    All terms in both sums are nonnegative; thus,
    \begin{equation}
        \| \Delta \mathbf{a} \|_1 = \sum_{i=0}^{2^n - 1} | a_i - \tilde{a}_i | = 2 \sum_{a_i \ge \tilde{a}_i} (a_i - \tilde{a}_i).
        \label{eq:sum-of-positives}
    \end{equation}

    Now, because $\mathbf{a}$ has support $d$, the sum on the right-hand side of \autoref{eq:sum-of-positives} will have at most $d$ values that contribute to it. We can therefore interpret it as a $d$-dimensional vector and apply the equivalence of norms,
    \begin{equation}
        \sum_{a_i \ge \tilde{a}_i} (a_i - \tilde{a}_i) \le \sqrt{d} \left(\sum_{a_i \ge \tilde{a}_i} (a_i - \tilde{a}_i)^2\right)^{1/2}.
    \end{equation}
    The right-hand side is evidently less or equal to $\sqrt{d} \| \Delta \mathbf{a} \|_2$, and so we find the sufficient condition
    \begin{equation}
         T(\rho, \sigma) \le \sqrt{d} \| \Delta \mathbf{a} \|_2 \le \varepsilon \impliedby \| \Delta \mathbf{a} \|_2 \le \frac{\varepsilon}{\sqrt{d}}.
    \end{equation}
    If we propagate the $1/\sqrt{d}$ factor throughout the proof of \autoref{thm:upperboundtwonorm}, we get the linear scaling.
    
    Assuming $w_*$ is lower-bounded by a positive constant and fixed confidence $\delta$, the bound becomes $N = \bigO(d/\varepsilon^2)$. We use the same reduction argument as \autoref{thm:upperboundtwonorm}. Once again, just knowing $F > 1/2$ does not bypass the $\Omega(d/\varepsilon^2)$ requirement for bounding the total absolute error~\cite{waggoner2015}. Hence, for $w_* = \Omega(1)$ and fixed $\delta$, $N=\Theta(d/\varepsilon^2)$.
\end{proof}

\subsection{Proof of \autoref{thm:upperboundrandomsampling}}
\label{appendix:proof-theorem-3}

\upperboundrandomsampling*

\begin{proof}
    Let $a_b$ be the $b$-th element of $\mathbf{a}$, $\hat{a}_b$ be the estimate computed by evaluating $2^{-n}\mathbf{h}_b^T\hat{\mathbf{w}}$, and $\tilde{a}_b$ be the estimate computed by randomly sampling $M$ elements of $\hat{\mathbf{w}}$. We want to bound the error $|a_b - \tilde{a}_b|$. Using the triangle inequality, we can split it into two additive errors,
    \begin{equation}
        |a_b - \tilde{a}_b| \le |a_b - \hat{a}_b| + |\hat{a}_b - \tilde{a}_b|,
    \end{equation}
    which we will call the \emph{estimation error} and the \emph{sampling error}, respectively.
    
    Let us first consider the estimation error. Regardless of the number of Bell sampling measurements, the difference between target and true estimate will be bounded by
    \begin{equation}
        |a_b - \hat{a}_b| \le \| \mathbf{a} - \hat{\mathbf{a}} \|_\infty \le \| \mathbf{a} - \hat{\mathbf{a}} \|_2.
    \end{equation}
    Additionally, \autoref{thm:upperboundtwonorm} tells us that, with probability at least $1-\delta'$, we can achieve $\| \mathbf{a} - \hat{\mathbf{a}} \|_2 \le \varepsilon'$ by using $N = \bigO(\log(1/\delta')/(w_*^2\varepsilon'^2))$ outcomes. Hence, under these conditions, we will have $|a_b - \hat{a}_b| \le \varepsilon'$.
    
    For the sampling error, we can apply Hoeffding's inequality~\cite{boucheron2013}, as the samples in $\hat{\mathcal{A}}_b$ are independent when conditioned on the Bell sampling statistics, and averaging over the latter preserves the bound. Considering that each sample lies within the interval $[-\frac{1}{M}, \frac{1}{M}]$,
    \begin{equation}
        \Pr(|\hat{a}_b - \tilde{a}_b| \ge \varepsilon'') \le 2 \exp\left(-\frac{M \varepsilon''^2}{2}\right).
    \end{equation}
    Therefore, with probability at least $1-\delta''$, we can achieve $|\hat{a}_b - \tilde{a}_b| \le \varepsilon''$ by using $M = \bigO(\log(1/\delta'')/\varepsilon''^2)$ samples. Because $a_b \ge 0$, lower-clipping the value at zero cannot increase the error.
    
    We conclude by considering the union bound of the two events and setting $\varepsilon' = \varepsilon'' = \varepsilon$ and $\delta' = \delta'' = \delta$. Compared to the argument in~\cite{wang2025}, the simplicity of this proof stems from the fact that the number of samples required to estimate $\mathbf{a}$ is independent of graph size, which was the BSQN authors' primary motivation for deriving the single-parameter estimation protocol.
\end{proof}

\end{document}